%% file: main.tex
\documentclass[a4paper,fleqn]{cas-dc}
\usepackage{tikz}
\providecommand{\Description}[1]{}  
\usetikzlibrary{positioning, arrows.meta, fit, backgrounds, shapes.geometric, calc, decorations.pathreplacing, patterns}
\usepackage[underline=false]{pgf-umlsd}

\usepackage[numbers]{natbib}
\setcitestyle{square}
\usepackage{amsmath}  
\usepackage[table]{xcolor}   
\usepackage{colortbl}
\usepackage{listings}
\usepackage{subcaption}
\usepackage[super]{nth}
\usepackage{placeins} 
\usepackage[ruled,vlined,linesnumbered]{algorithm2e} 

\usepackage{braket}
\usepackage{siunitx}
\DeclareSIUnit\hartree{Ha}

\def\tsc#1{\csdef{#1}{\textsc{\lowercase{#1}}\xspace}}
\tsc{WGM}
\tsc{QE}

\usepackage{booktabs}
\usepackage{tabularx}
\usepackage{array}

\newcolumntype{Y}{>{\raggedright\arraybackslash}X}
\newcolumntype{Z}{>{\raggedright\arraybackslash\footnotesize}X}

\makeatletter
\AtBeginDocument{
  \DeclareSymbolFont{fixsymbols}{OMS}{cmsy}{m}{n}
  \DeclareSymbolFont{fixlargesymbols}{OMX}{cmex}{m}{n}
  \let\sum\relax
  \DeclareMathSymbol{\sum}{\mathop}{fixlargesymbols}{"50}
  \let\langle\relax
  \let\rangle\relax
  \DeclareMathDelimiter{\langle}{\mathopen}{fixsymbols}{"68}{fixlargesymbols}{"0A}
  \DeclareMathDelimiter{\rangle}{\mathclose}{fixsymbols}{"69}{fixlargesymbols}{"0B}
}
\makeatother

\definecolor{fgcs@header}{RGB}{230,237,245}
\definecolor{fgcs@best}{RGB}{220,240,220}

\begin{document}
\let\WriteBookmarks\relax
\def\floatpagepagefraction{1}
\def\textpagefraction{.001}

\shorttitle{A Minimal Closed-Loop SQD for Electronic Structure on HPC--QC Systems}
\shortauthors{R. S. Raigada-Garc\'\i a et al.}

\title [mode = title]{A Minimal Closed-Loop SQD Workflow for Electronic Structure on HPC--QC Systems}

\author[1]{Ricard S. Raigada-Garc\'\i a}[orcid=0009-0009-9684-4745]
\ead{ricard.santiago.raigada@upc.edu}
\credit{Writing -- original draft, Software, Methodology, Investigation, Formal analysis}

\author[2]{Sergio Iserte}[orcid=0000-0003-3654-7924]
\cormark[1]
\ead{sergio.iserte@bsc.es}
\credit{Writing -- review \& editing, Resources, Investigation, Conceptualization}

\author[2]{{\'I}\~nigo Arejula~Aisa}[orcid=0009-0006-7354-0915]
\ead{inigo.arejula@bsc.es}
\credit{}

\author[2]{Annika Nel}[orcid=0009-0009-1391-9765]
\ead{annika.nel@bsc.es}
\credit{}

\author[2]{Antonio J. Peña}[orcid=0000-0002-3575-4617]
\ead{antonio.pena@bsc.es}
\credit{}

\affiliation[1]{organization={Universitat Polit\`ecnica de Catalunya (UPC)},
                city={Barcelona}, country={Spain}}
\affiliation[2]{organization={Barcelona Supercomputing Center (BSC)},
                city={Barcelona}, country={Spain}}

\cortext[cor1]{Corresponding author}


\begin{abstract}
Sample-based Quantum Diagonalization (SQD) uses a quantum processor (QPU) to sample electronic configurations and a high-performance computing (HPC) system to diagonalize the molecular Hamiltonian in the sampled subspace. Closed-loop SQD feeds each classical solution back into the next quantum circuit, but the demonstration reported so far relies on population-based parameter searches, orbital optimization, and a leadership-class supercomputer. We present a minimal closed-loop SQD workflow for multireference electronic structure. Its feedback is a closed-form extraction of double-excitation amplitudes from the configuration-interaction coefficients of the previous iteration, blended through a single hyperparameter, and every sampled bitstring accumulates into a growing pool, so the variational energy never increases across iterations. We also evaluate a bounded exploratory perturbation of the amplitudes, which must be built in the symmetric pair-index layout of the ansatz to reach the circuit intact. We run the workflow end to end on the chromium dimer (Cr$_2$, CAS(12e,12o), 24 qubits), coupling MPI+OpenMP distributed Davidson diagonalization on the CESGA Qmio supercomputer with the IBM Heron r2 QPU \texttt{ibm\_\allowbreak marrakesh} through the cloud. Over three repetitions, energies lie $2.85\pm0.60$~mHa from the exact CASCI reference, $1.6\times$ closer than CCSD(T); six perturbed runs reach $2.16\pm0.46$~mHa, within run-to-run dispersion. Diagonalization takes $71$--$91\%$ of wall time as the pool grows, the allocation idles $5.6$--$24.8\%$ of wall time waiting on the QPU, and remote queuing drives most run-to-run variability. With an exact reference and no optimizer noise, the workflow also serves as a correctness-checkable testbed for HPC--QC runtime and scheduling research.
\end{abstract}



\maketitle

\section{Introduction}\label{sec:intr}

Quantum computing (QC) is expected to deliver its earliest practical value on electronic-structure simulation---predicting the lowest-energy state of a system of interacting electrons from first principles---but near-term quantum processors (QPUs) remain constrained by noise, limited qubit counts, and restricted circuit depth. The most plausible route to useful computation is therefore quantum-centric supercomputing (HPC--QC)~\cite{Alexeev2024QCSCPerspective}, in which QPUs act as accelerators inside classical high-performance computing (HPC) workflows under a single orchestration framework: HPC owns compilation, scheduling, error mitigation, and iterative control, while the QPU executes short sampling kernels. The resulting applications are closed loops in which a classical stage running on an HPC allocation repeatedly launches a quantum stage, blocks on a remote QPU with its own queue, and consumes the returned samples to decide the next quantum call. How such loops should be scheduled, how much of the allocation idles while the QPU is busy, and how resources could be reshaped between classical and quantum phases remain open systems questions.

The computational difficulty of these problems is concentrated in the \emph{multireference} regime, where the target state cannot be approximated by a single dominant basis state (a \emph{configuration}) and many configurations of comparable weight must be represented at once. There, single-reference methods that build their approximation around one dominant configuration (perturbation theory, coupled-cluster expansions, mean-field ansatzes) can fail qualitatively, not merely lose accuracy~\cite{Larsson2022ChromiumDimer}, while exact diagonalization over all configurations grows combinatorially with problem size. Sample-based Quantum Diagonalization (SQD)~\cite{RobledoMoreno2025SciAdv} targets this regime by turning the QPU from an energy estimator into a sampler: the QPU draws bitstrings from a parametrized circuit, the Local Unitary Cluster Jastrow (LUCJ) ansatz~\cite{Motta2023LUCJ}, each bitstring identifying one configuration, and an HPC routine projects the Hamiltonian onto the subspace spanned by the sampled configurations and diagonalizes it---a step parallelized with MPI+OpenMP whose cost grows with the subspace. In closed-loop form, the classical result steers the next round of sampling toward more informative configurations, much like an iterative solver that reuses each round's output to improve the next. A recent closed-loop demonstration coupling an IBM Heron QPU with the Fugaku supercomputer~\cite{Shirakawa2025ClosedLoop} shows that this architecture is technically viable.

Such large-scale schemes, however, rely on a leadership-class system, large active spaces, population-based parameter searches, continuous orbital optimization, and tightly coupled quantum--classical coordination at every iteration. This machinery makes them costly to reproduce and entangles runtime behavior with optimizer stochasticity, so they are poor vehicles for studying HPC--QC runtimes and scheduling. This raises a natural question: can the closed-loop feedback be reduced to a minimal update rule---driven only by the coefficients recovered from the previous sampling round, with no iterative search of its own---while still recovering the energy improvements reported for more elaborate schemes?

We study this question on the chromium dimer, Cr$_2$, a compact yet demanding multireference benchmark. Its strong correlation is concentrated in an active space of 12 electrons in 12 orbitals (CAS(12e,12o), built from the \(3d\) and \(4s\) orbitals of the two atoms), which maps to 24 qubits under a standard fermion-to-qubit encoding, yet single-reference methods still produce a qualitatively wrong energy curve as the two atoms are pulled apart~\cite{Larsson2022ChromiumDimer}. For a systems study this combination is ideal: the instance is small and fixed-size, so the exact CASCI energy can be computed and used as a correctness oracle, yet it is hard enough that CCSD(T), the standard single-reference method, does not reach it. We adapt closed-loop SQD to this controlled setting and simplify its feedback: the ansatz is updated directly from the configuration-interaction (CI) coefficients recovered by SQD, without orbital rotation or Hamiltonian re-optimization, and all sampled bitstrings are accumulated into a growing pool rather than resampled from scratch at every round. We evaluate this workflow end to end on a real superconducting quantum processor, the IBM Quantum Cloud service (Heron-class \texttt{ibm\_\allowbreak marrakesh}), using PySCF-derived Cr$_2$ active-space integrals and a CCSD/MP2/HF-seeded ansatz, across three independent repetitions.

Our main contributions are as follows:
\begin{enumerate}
    \item \emph{A minimal closed-loop update rule.} We replace the differential-evolution search over LUCJ parameters and the L-BFGS orbital-rotation refinement of previous work with a deterministic, closed-form extraction of double-excitation amplitudes from the mixed \(\alpha\)-\(\beta\) CI coefficients of the SQD-selected subspace, blended with the previous iteration's amplitudes through a single carryover-scale hyperparameter. The loop adds no optimizer noise of its own.

    \item \emph{Monotonic bitstring-pool accumulation.} Rather than restarting the sampled configuration set at every quantum call, we accumulate the union of all bitstrings observed across iterations into a single growing pool and diagonalize on it at each step, so the classical stage's working set grows monotonically across iterations.


    \item \emph{A file-coupled execution model with one remote call per iteration.} The classical and quantum stages run as two processes on the same HPC allocation and exchange data only through files on the job's shared filesystem. Each iteration issues exactly one remote QPU call, so the loop alternates a QPU-bound phase with an HPC-bound phase whose cost follows from the pool size. The coupling adds about 3~s per iteration and exposes the boundary at which a scheduler or a malleable runtime can act.

    \item \emph{Accuracy, time, and cost characterization on real quantum hardware.} In three repetitions of the full loop against \texttt{ibm\_\allowbreak marrakesh}, energies lie $2.85\pm0.60$~mHa from the exact CASCI reference ($1.6\times$ tighter than CCSD(T)) and agree within $1.08$~mHa. Decomposing each iteration into QPU wait and classical work, diagonalization dominates wall time ($71$--$91\%$) as the pool grows, the allocation idles $5.6$--$24.8\%$ of wall time blocked on the QPU (8--33 idle core-hours per run), and remote queuing drives most run-to-run variability. The marginal cost of accuracy rises from ${\sim}10^{-2}$ to $10^{2}$--$10^{3}$ core-hours per mHa over a run.
\end{enumerate}


\noindent Beyond the benchmark results, this minimal workflow lowers the entry barrier to HPC--QC systems research. Because the reference is exact and the loop has no stochastic optimizer, it serves as a correctness-checkable testbed in which runtime, malleability, and co-scheduling changes can be evaluated for both performance and correctness.

Section~\ref{sec:back} introduces background on Cr$_2$, SQD, and the LUCJ ansatz; Section~\ref{sec:rela} reviews related work; Section~\ref{sec:meth} describes the closed-loop update rule, its exploration-augmented extension, and the execution model; Section~\ref{sec:eval} reports the HPC and QPU platforms, baselines, metrics, and results; Section~\ref{sec:disc} discusses implications for HPC--QC systems research and the limitations of the study; and Section~\ref{sec:conc} concludes.

\section{Background}\label{sec:back}

We first characterize the multireference electronic structure of the chromium dimer and the resulting active-space construction (Section~\ref{subsec:cr2}). We then describe SQD, which provides the hybrid classical--quantum diagonalization framework used throughout this work (Section~\ref{subsec:sqd}). Finally, we introduce the LUCJ/UCJ ansatz family employed to prepare the sampled wavefunction (Section~\ref{subsec:lucj}).

\subsection{The Chromium Dimer as a Multireference Benchmark}\label{subsec:cr2}

Cr$_2$ is a standard benchmark for strongly correlated electronic structure: it has a formal sextuple bond built from 3d and 4s orbital overlaps, yet exhibits weak binding, a short equilibrium distance, and a shallow, structured potential energy curve rather than a single smooth well \cite{Larsson2022ChromiumDimer}. 
These features imply a ground state dominated by entangled superpositions of many near-degenerate configurations, with the Hartree--Fock determinant contributing only a small weight. 
Single-reference methods such as coupled-cluster singles--and--doubles (CCSD) and its extension with perturbative triples, CCSD(T), therefore fail qualitatively on Cr$_2$, motivating multireference treatments including complete-active-space, density-matrix-renormalization-group, and selected configuration interaction, which can reach near--full configuration interaction accuracy in modest bases \cite{Larsson2022ChromiumDimer,Holmes2016HCI}.

The minimal active space capturing this multireference behavior is CAS(12e,12o), built from the 3d and 4s orbitals of the two chromium atoms \cite{Larsson2022ChromiumDimer}.
In a STO-3G basis this corresponds to 12 active spatial orbitals and 12 valence electrons after freezing 18 core orbitals (36 electrons), leading to
\begin{equation}\label{eq:cr2-hilbert}
    N_{\det} = \binom{12}{6}^2 = 924^2 = 853{,}776
\end{equation}
determinants for a CAS(12e,12o) space with $n_\alpha = n_\beta = 6$, and a 24-qubit Jordan--Wigner encoding. 
Although several orders of magnitude smaller than the [2Fe-2S] and [4Fe-4S] active spaces used in~\cite{Shirakawa2025ClosedLoop,RobledoMoreno2025SciAdv}, the Cr$_2$ Hilbert space in Equation~\eqref{eq:cr2-hilbert} still exceeds brute-force exact diagonalization on commodity hardware and requires the closed loop to traverse multiple excitation levels---from a near-Hartree--Fock seed to the dominant $\delta$-bonding configurations---before convergence.

\subsection{Sample-Based Quantum Diagonalization}\label{subsec:sqd}

Sample-based quantum diagonalization (SQD) approximates the ground state of $\hat{H}$ by combining quantum sampling with classical selected configuration interaction~\cite{RobledoMoreno2025SciAdv}.
A parametrized quantum circuit prepares a wavefunction ansatz $\ket{\Psi}$; repeated measurements in the computational basis yield bitstrings, each representing a Slater determinant under a fixed fermion-to-qubit encoding. 
The classical stage projects and diagonalizes $\hat{H}$ onto the subspace $S$ spanned by a selected set of sampled configurations,
\begin{equation}\label{eq:projected-h}
    \hat{H}_S = \hat{P}_S \hat{H} \hat{P}_S, \qquad \hat{P}_S = \sum_{x \in S} \ket{x}\bra{x},
\end{equation}
producing an approximate eigenstate
\begin{equation}\label{eq:sci-wavefunction}
    \ket{\psi_S} = \sum_{x \in S} \psi_x \ket{x},
\end{equation}
whose energy serves as the best available ground-state estimate at fixed $S$ \cite{RobledoMoreno2025SciAdv}.

On real hardware, the sampled distribution is noisy and may include configurations outside the desired symmetry sector~\cite{RobledoMoreno2025SciAdv}. 
SQD therefore applies symmetry-preserving error mitigation and configuration recovery to clean the sampled set before diagonalization, improving the quality of $\ket{\psi_S}$. 
Because the accuracy of the approximation depends on both the size and composition of $S$, SQD naturally benefits from a closed-loop workflow in which information from $\ket{\psi_S}$ (e.g., recovered configuration interaction (CI) coefficients) is fed back to update the circuit parameters and guide subsequent quantum sampling toward more informative configurations \cite{Shirakawa2025ClosedLoop,RobledoMoreno2025SciAdv}.

\subsection{The Unitary/Local Unitary Cluster Jastrow Ansatz}\label{subsec:lucj}

The quantum circuit used for sampling $\ket{\Psi}$ is based on the Unitary Cluster Jastrow (UCJ) family and its hardware-efficient Local UCJ (LUCJ) variant \cite{Motta2023LUCJ}.
Starting from a Hartree--Fock reference $\ket{\text{HF}}$, the ansatz applies a product of $n_\text{reps}$ layers that combine orbital-rotation unitaries with diagonal Jastrow-like phase gates parametrized by single- and double-excitation amplitudes $t_1$ and $t_2$:
\begin{equation}\label{eq:ucj}
    \ket{\Psi(t_1, t_2)} = \left(\prod_{k=1}^{n_\text{reps}} \hat{\mathcal{U}}_k\, e^{i\hat{\mathcal{J}}_k}\, \hat{\mathcal{U}}_k^{\dagger}\right)\ket{\text{HF}},
\end{equation}
where the $\hat{\mathcal{U}}_k$ are orbital-rotation unitaries and $\hat{\mathcal{J}}_k$ are one- and two-body diagonal Jastrow generators built from the $t_1$ and $t_2$ amplitudes restricted to a set of interaction pairs; the LUCJ variant restricts these pairs to match a target hardware connectivity (e.g., linear, square, or heavy-hex), avoiding the SWAP overhead of an all--to--all ansatz \cite{Motta2023LUCJ}.

In practice, $t_1$ and $t_2$ are initialized from classical  CCSD calculations, since CCSD amplitudes have empirically been found to yield accurate initial guesses for molecular systems up to about 20 active orbitals, with degrading quality beyond 30 orbitals \cite{Shirakawa2025ClosedLoop}.
For systems such as Cr$_2$, where CCSD itself may fail to converge due to the underlying multireference character, a cascading fallback to second-order M{\o}ller--Plesset perturbation theory (MP2) or, in the last resort, to the null (Hartree--Fock) amplitudes is required to obtain a well-defined starting ansatz \cite{Larsson2022ChromiumDimer,Shirakawa2025ClosedLoop}.

Because $t_1$ and $t_2$ determine both the support and the relative weights of the sampled distribution, refining these amplitudes after each quantum sampling round---informed by the configurations and coefficients recovered from the previous SQD diagonalization---directly targets the subspace $S$ toward the configurations carrying the largest weight in $\ket{\psi_S}$, which is the mechanism exploited by the closed loop described in Section~\ref{sec:meth} \cite{Shirakawa2025ClosedLoop,RobledoMoreno2025SciAdv}.


\section{Related Work}\label{sec:rela}

We position this work along three lines: sampling-based quantum algorithms for electronic structure, the systems that integrate QPUs into HPC centers, and the resource-management mechanisms that hybrid workloads expose.

\subsection{Sample-Based Diagonalization for Electronic Structure}\label{subsec:rel_sqd}

Quantum phase estimation extracts eigenvalues exactly but requires long coherent circuits and fault-tolerant hardware~\cite{Preskill2018NISQ}, and the Variational Quantum Eigensolver shortens circuits at the cost of heavy measurement overhead and hard optimization landscapes, including barren plateaus~\cite{Peruzzo2014VQE,McClean2018BarrenPlateaus}. These limits motivated hybrids that confine the QPU to sampling. Quantum-selected configuration interaction (QSCI)~\cite{Kanno2023QSCI} and SQD~\cite{RobledoMoreno2025SciAdv} draw bitstrings from a parametrized circuit, interpret them as determinants, and diagonalize the Hamiltonian classically in the sampled subspace; sample-based Krylov diagonalization~\cite{Yu2025SampleKrylov} follows the same pattern with Krylov-generated states. SQD has been applied beyond the reach of exact diagonalization (N$_2$ and iron--sulfur clusters) and extended to excited states, intermolecular interactions, embedding, and methylene~\cite{RobledoMoreno2025SciAdv,Barison2025ExcitedSQD,Kaliakin2025IntermolecularSQD,Shajan2025DMETSQD,Liepuoniute2025MethyleneSQD}, typically with an LUCJ ansatz seeded from classical amplitudes~\cite{Motta2023LUCJ}. Reinholdt \emph{et al.}~\cite{Reinholdt2025QSCILimits}  show that QSCI-type methods can struggle to find new important determinants and yield less compact expansions than classical selected-CI heuristics~\cite{Holmes2016HCI}. This critique motivates both the closed loop, which steers sampling with classical feedback, and the use of an exactly solvable instance: on Cr$_2$/CAS(12e,12o) every claim about the sampled subspace can be checked against CASCI.

Shirakawa \emph{et al.}~\cite{Shirakawa2025ClosedLoop} closed the loop, coupling an IBM Heron QPU with Fugaku to update the LUCJ ansatz from the recovered CI information, with a differential-evolution parameter search, orbital optimization, and the SBD distributed diagonalizer~\cite{Shirakawa2026SBD}. Our workflow keeps their tensor-product subspace construction and SBD, and removes the search and orbital steps. Cr$_2$ is a standard multireference benchmark whose strong correlation sits in a compact active space yet defeats single-reference methods~\cite{Larsson2022ChromiumDimer}, which makes it a controlled instance for testing whether closed-loop SQD stays effective with simplified feedback.

\subsection{Integrating QPUs into HPC Systems}\label{subsec:rel_hpcqc}

Quantum-centric supercomputing treats the QPU as an accelerator under HPC orchestration~\cite{Alexeev2024QCSCPerspective}. Elsharkawy \emph{et al.}~\cite{Elsharkawy2025HPCQCTools}  review the programming tools available for this integration, and D\"obler and Jattana~\cite{Dobler2025SurveyHPCQC}  survey hardware architectures, software stacks, and benchmarks across more than one hundred works, calling for standardized interfaces between the layers. At the programming level, XACC~\cite{McCaskey2020XACC}  introduced a system-level, accelerator-style model for heterogeneous quantum--classical programs. At the facility level, Beck \emph{et al.}~\cite{Beck2024QCinHPC}  describe how quantum resources are exposed to users of a leadership computing center, Qmio~\cite{Cacheiro2025QMIO} integrates an on-premises QPU into the CESGA supercomputer used in this work, and Farooqi \emph{et al.}~\cite{Farooqi2026LRZStack}  couple a superconducting QPU with SuperMUC-NG through a SLURM plugin suite and report negligible orchestration overhead for VQE and QAOA. On the resource-manager side, Bacher \emph{et al.}~\cite{Bacher2025QRMI}  propose a reference architecture and Slurm plugin that schedule on-premises and cloud QPUs alongside classical jobs, and Pilot-Quantum~\cite{Mantha2024PilotQuantum,Mantha2026AdaptiveMiddleware}  applies the pilot-job abstraction to manage CPU, GPU, and QPU tasks in hybrid workflows. Our workflow uses the plainest variant of this landscape: a single batch job whose quantum stage calls a cloud QPU through Qiskit Runtime, with file-based exchange between stages. We adopt it on purpose, because it is the deployment most centers can reproduce today and it exposes the idle time that the mechanisms below target.

\subsection{Scheduling, Sharing, and Malleability for Hybrid Jobs}\label{subsec:rel_sched}

A closed-loop hybrid job alternates between classical phases that need many cores and quantum phases in which the classical allocation blocks on a remote call. Cipollini \emph{et al.}~\cite{CIPOLLINI2026108699} compare strategies for sharing a single QPU among concurrent hybrid applications, and Rocco \emph{et al.}~\cite{rocco_2025} argue for dynamic resource allocation of hybrid quantum--HPC jobs. Malleability, the ability of a running job to shrink or expand its allocation, has a mature MPI-side foundation: the DMR API~\cite{Iserte2018DMR}  turns applications malleable under Slurm, and recent work integrates reconfiguration engines and malleability-aware Slurm plugins, reporting large reductions in workload completion time on production clusters~\cite{Iserte2025MPIMalleability,Iserte2026DMRSpawning} . Circuit cutting offers a complementary lever on the quantum side: DQR~\cite{Raigada2026DQR} dispatches circuit fragments across heterogeneous backends. The minimal closed loop complements these mechanisms with a real SQD application with an exact reference energy, a single QPU call per iteration, and a measured split between classical work and QPU wait, against which a malleable or co-scheduled execution can be compared for both cost and correctness.

\section{Methodology}\label{sec:meth}

We describe a reproducible, systems-oriented workflow that implements the closed-loop SQD algorithm for multireference electronic structure. 
First, Section~\ref{subsec:active-space} details the active-space construction and classical initialization used to define the fixed problem Hamiltonian and the seed amplitudes for the LUCJ/UCJ ansatz. 
Next, Section~\ref{subsec:closed-loop-update} presents the closed-loop update rule: a deterministic, CI-coefficient-driven procedure that accumulates sampled configurations, performs SQD diagonalization on the growing pool, and extracts $t_2$ amplitude updates via a single carryover hyperparameter. 
Section~\ref{subsec:t2-perturbation} then extends this update rule with a bounded exploratory perturbation.
Finally, Section~\ref{subsec:qpu-execution} describes circuit instantiation and transpilation optimizations for the target QPU, which is introduced in Section~\ref{sec:eval}. Together, these subsections specify the algorithmic primitives, dataflows, and execution choices required to reproduce the closed-loop SQD workflow.

Before targeting Cr$_2$, we validated the closed-loop implementation end to end on the water molecule (H$_2$O/STO-3G), whose small active space can be solved exactly. This instance served to debug the quantum and classical stages and to verify the correctness of the recovered energies against the exact reference. However, its sampled configurations covered the full active space within the first iterations, so the loop converged almost immediately and left no room to observe the iteration-to-iteration behavior this study targets. This motivated the choice of a larger, strongly correlated system.

Figure~\ref{fig:pipeline-overview} shows this workflow end to end before the subsections detail each part. Two processes alternate: a \emph{classical stage} and a \emph{quantum stage}, both launched on the same computational resources---the quantum stage is a local process, not something that runs on the QPU itself; only the circuit-execution call it makes partway through reaches the remote backend. They never share memory; every exchange among them is a file on the filesystem the job shares (bitstring pools, reduced density matrices, and the amplitude tensors), and the classical-stage orchestrator launches the quantum stage once per iteration and blocks until that file appears. We use \emph{classical stage} and \emph{quantum stage} throughout the rest of the paper to refer to these two processes; Figure~\ref{fig:pipeline-overview} shows what each does and how they pass data across iterations, while Figure~\ref{fig:iteration-timeline} in Section~\ref{subsec:eval-platform} shows where each step actually executes and in what order within a single iteration.

\input{pipeline-diagram.tex}

\subsection{Active-Space Construction and Classical Seed}\label{subsec:active-space}

We construct Cr$_2$ at the equilibrium bond length $r = 1.679$~\AA{} in the STO-3G basis and use restricted Hartree--Fock (RHF) as the mean-field reference. 
Because the near-degenerate 3d manifold makes SCF convergence delicate, the RHF procedure uses an atomic-density initial guess, a 0.3~Hartree level shift, and convergence thresholds of $10^{-9}$~Hartree over up to 500 iterations. 
The active space is defined by freezing the lowest 18 molecular orbitals (1s, 2s, 2p, 3s, 3p on each chromium atom) and retaining the 12 valence 3d+4s orbitals, matching the CAS(12e,12o) space characterized by Equation~\eqref{eq:cr2-hilbert}. The active-space one- and two-body integrals, together with the nuclear repulsion and core energy, are obtained by projecting the RHF orbitals onto this window and performing a complete active space configuration interaction (CASCI) construction.

Unconstrained full CI in this space may converge to a triplet root rather than the true singlet ground state, since both share the same $(n_\alpha,n_\beta)=(6,6)$ particle-number sector. 
We therefore enforce spin adaptation by using a spin-$0$ CI solver for the CASCI reference, so that the exact-diagonalization baseline corresponds to the correct $^1\Sigma_g^+$ ground state.

The initial $t_1$ and $t_2$ amplitudes for the ansatz in Equation~\eqref{eq:ucj} are obtained from a CCSD calculation over the same frozen-core partition. 
Since Cr$_2$ is strongly multireference, CCSD may fail to converge; in that case, we fall back to MP2 doubles amplitudes, and if MP2 also fails, to the null amplitudes corresponding to a Hartree--Fock seed. 
This CCSD $\to$ MP2 $\to$ HF initialization guarantees a well-defined starting point for the closed loop, even when the mean-field seed is a poor approximation to the target state. For the Cr$_2$/STO-3G geometry and active space used throughout this work, CCSD reaches a converged stationary point (Section~\ref{subsec:eval-config} reports its T1 diagnostic), so the CCSD branch is the one seeding every repetition reported in Section~\ref{sec:eval}.

\subsection{Closed-loop Update Rule}\label{subsec:closed-loop-update}

The closed loop iterates a fixed sequence of four operations (circuit construction and sampling, bitstring-pool accumulation, SQD diagonalization, and amplitude update) for at most \texttt{max\_\allowbreak iter\_\allowbreak qc} rounds, with a minimum of \texttt{min\_\allowbreak iter\_\allowbreak qc} rounds before checking convergence. 
Unlike prior work, the active-space Hamiltonian is held fixed and no orbital rotations are performed; only the $t_2$ doubles amplitudes of the LUCJ/UCJ ansatz are updated, while $t_1$ remains at its CCSD/MP2/HF seed.

At iteration $k$ the QPU samples the circuit prepared from the current $(t_1,\,t_2)$, producing a raw bitstring set $\widetilde{\mathcal{X}}_k$ of single-spin-sector ($\alpha$) strings; $\widetilde{\mathcal{X}}_k$ preserves each string's shot multiplicity as measured (Section~\ref{subsec:qpu-execution}), while the accumulated pool below does not, since it is a set.
We maintain a monotonically growing pool of observed strings,
\begin{equation}\label{eq:pool-accumulation}
    \mathcal{P}_k = \mathcal{P}_{k-1} \cup \widetilde{\mathcal{X}}_k, \qquad \mathcal{P}_0 = \emptyset,
\end{equation}
and diagonalize $\hat{H}$ on the tensor-product subspace
\begin{equation}\label{eq:tensor-subspace}
    S_k = \mathcal{P}_k \otimes \mathcal{P}_k, \qquad \dim S_k = |\mathcal{P}_k|^2,
\end{equation}
using the same accumulated string set $\mathcal{P}_k$ for both the $\alpha$- and $\beta$-determinant halves of every basis configuration. This mirrors the tensor-product basis construction of the closed-loop SQD architecture this work adapts~\cite{Shirakawa2025ClosedLoop}, which folds the sampled $\alpha$- and $\beta$-halves of every measured configuration into a single pool of unique half-configurations for the same reason: every entry of the resulting basis is dense, avoiding the sparse-array bookkeeping a separately-tracked pair of $\alpha$/$\beta$ pools would require. One consequence is that $S_k$ contains $(\alpha,\beta)$ pairs never jointly observed in a single measured determinant, since every string in $\mathcal{P}_k$ is paired with every other string in $\mathcal{P}_k$ regardless of which half of which shot it came from. As $|\mathcal{P}_k|$ approaches the $\binom{12}{6}=924$ single-spin-sector strings admitted by the active space, $S_k$ approaches the full $853{,}776$-determinant space of Equation~\eqref{eq:cr2-hilbert} and $\delta$ approaches zero by construction; Section~\ref{subsec:eval-remote} reports how much of that space the QPU budget used here actually reaches.

This design replaces a multi-walker stochastic search with a single deterministic trajectory whose explored subspace grows monotonically. Because the string pool never shrinks, $S_{k-1}\subseteq S_k$, and the variational principle guarantees a non-increasing energy sequence, $E^{(k)}\le E^{(k-1)}$, bounded below by the CASCI energy of Equation~\eqref{eq:casci-ref}; since Equation~\eqref{eq:pool-accumulation} never discards a previously sampled string, this bound is exact rather than a statement up to sampling noise. The configuration-recovery and subspace-selection stages of Section~\ref{subsec:eval-platform} are fixed-duration steps that reproduce the timing profile of a companion malleable-jobs baseline and do not filter or reweight $\mathcal{P}_k$, so they leave this containment intact.

Diagonalizing $\hat{H}_{S_k}$ on $S_k$ produces the approximate eigenstate $\ket{\psi_S}$ of Equation~\eqref{eq:sci-wavefunction}, with coefficients decomposed into $\alpha$- and $\beta$-strings $\psi_{ab}$ indexed by $\alpha$-determinant $a$ and $\beta$-determinant $b$. Let $c_0=\psi_{a_{\mathrm{HF}},b_{\mathrm{HF}}}$ denote the HF reference coefficient within $S_k$. For each mixed $\alpha$-$\beta$ double excitation (an $\alpha$ excitation $i\!\to\!a$ and a $\beta$ excitation $j\!\to\!b$) the leading-order correspondence between the unitary coupled-cluster doubles expansion and the CI expansion yields a closed-form extraction,
\begin{equation}\label{eq:t2-extraction}
    t_2^{\mathrm{SCI}}[i,j,a,b] \approx \frac{\psi_{(i\to a),(j\to b)}}{c_0},
\end{equation}

where the numerator is the CI coefficient of the determinant obtained from HF by exciting $i\to a$ in the $\alpha$ sector and $j\to b$ in the $\beta$ sector. Equation~\eqref{eq:t2-extraction} requires no optimization and is evaluated once per iteration over all mixed $\alpha$-$\beta$ double excitations present in $S_k$.

The newly extracted amplitudes are blended with the previous iterate via a single scalar carryover hyperparameter $\gamma\in[0,1]$:
\begin{equation}\label{eq:t2-blend}
    t_2^{(k)} = \gamma\,t_2^{\mathrm{SCI}} + (1-\gamma)\,t_2^{(k-1)},
\end{equation}
with $t_2^{(0)}$ set to the CCSD/MP2/HF seed. Equation~\eqref{eq:t2-blend} is the entirety of the parameter-update mechanism and replaces the differential-evolution walker population and orbital-rotation refinements used elsewhere; $\gamma$ trades responsiveness to new information against stability to sampling noise. $t_2$ here has no separate same-spin ($\alpha\alpha$, $\beta\beta$) block to update: the spin-balanced UCJ ansatz of Equation~\eqref{eq:ucj} builds its diagonal Coulomb generator from this single mixed-spin tensor alone, matching the restricted-CCSD convention of the seed itself, so Equation~\eqref{eq:t2-blend} updates the only doubles-amplitude degree of freedom the ansatz has.

The loop terminates when either \texttt{max\_iter\_qc} rounds have been executed, or---after at least \texttt{min\_iter\_qc} rounds---the energy from the diagonalization on $\mathcal{P}_k$ changes by less than tolerance $\varepsilon$:
\begin{equation}\label{eq:convergence}
    \bigl|E^{(k)}-E^{(k-1)}\bigr| < \varepsilon,
\end{equation}
where $E^{(k)}$ is the lowest eigenvalue obtained from the diagonalization at iteration $k$, including fixed nuclear repulsion.

The pool-accumulation strategy of Equation~\eqref{eq:pool-accumulation} reduces variance by reusing information across rounds and avoids reinitializing the diagonalization; the closed-form extraction of Equation~\eqref{eq:t2-extraction} requires one division for each of the $n_\alpha n_\beta n_v^2$ mixed excitation index tuples $(i,j,a,b)$ of the fixed active space---independent of $|\mathcal{P}_k|$ or the iteration number---and is trivially parallelizable across those tuples. Diagonalizing $\hat{H}_{S_k}$, by contrast, does scale with the pool: its cost grows quadratically in $|\mathcal{P}_k|$ through $\dim S_k = |\mathcal{P}_k|^2$ of Equation~\eqref{eq:tensor-subspace}, and is the dominant cost identified in Section~\ref{subsec:eval-remote}.

\subsection{Exploration-Augmented Amplitude Update}\label{subsec:t2-perturbation}

The update rule of Equation~\eqref{eq:t2-blend} is purely exploitative: $t_2^{\mathrm{SCI}}$ is extracted only from configurations already present in $\mathcal{P}_k$, so the loop has no mechanism to inject sampling probability into regions of Hilbert space the accumulated pool has not yet covered. We evaluate a bounded exploratory extension that adds a decaying random term to the blended amplitudes,

\begin{equation}\label{eq:t2-blend-explore}
    t_2^{(k)} = \gamma\,t_2^{\mathrm{SCI}} + (1-\gamma)\,t_2^{(k-1)} + \eta_k,
\end{equation}

with $\eta_k = 0$ recovering Equation~\eqref{eq:t2-blend} exactly, so disabling the perturbation is a strict special case of Equation~\eqref{eq:t2-blend-explore} rather than a separate update rule. The magnitude of $\eta_k$ follows an exponentially decaying schedule,

\begin{equation}\label{eq:pert-schedule}
    \sigma_k = \sigma_0\,(1-\rho)^k,
\end{equation}

so exploration is the strongest early, when $\mathcal{P}_k$ is small and least representative of the target state, and vanishes as the loop proceeds.

$\eta_k$ cannot be drawn as an independent Gaussian variable at each index $(i,j,a,b)$. The ansatz construction of Equation~\eqref{eq:ucj} reshapes $t_2$ into a square matrix indexed by the combined pair $(i,a)$ and $(j,b)$,

\begin{equation}\label{eq:t2-reshape}
    [R(t_2)]_{(i,a),(j,b)} = t_2[i,j,a,b],
\end{equation}

and diagonalizes $R(t_2)$ to obtain the orbital rotations and Jastrow coefficients used to build $\hat{\mathcal{U}}_k$ and $\hat{\mathcal{J}}_k$. This diagonalization requires $R(t_2) = R(t_2)^\top$, equivalent to the exchange symmetry $t_2[i,j,a,b] = t_2[j,i,b,a]$ already satisfied by the amplitudes of Equation~\eqref{eq:t2-extraction}. An entrywise-independent perturbation breaks this symmetry in general; since the underlying symmetric-eigenvalue routine reads a single triangle of its input without validating the other, the effect is not a runtime error but a silent, deterministic loss of roughly half the intended perturbation. We instead construct $\eta_k$ directly in the symmetric layout of Equation~\eqref{eq:t2-reshape}:

\begin{equation}\label{eq:pert-construction}
    G_k \sim \mathcal{N}(0,\sigma_k^2), \qquad \Delta_k = \tfrac{1}{2}\bigl(G_k + G_k^\top\bigr), \qquad \eta_k = R^{-1}(\Delta_k),
\end{equation}

where $G_k$ is drawn with the same shape as $R(t_2)$. By construction, $t_2^{(k)}$ from Equation~\eqref{eq:t2-blend-explore} satisfies the same exchange symmetry as Equation~\eqref{eq:t2-extraction} for any $\sigma_k$, so the realized perturbation reaches the ansatz of Equation~\eqref{eq:ucj} intact. The symmetrization in Equation~\eqref{eq:pert-construction} halves the variance of the off-diagonal entries of $\Delta_k$ relative to $\sigma_k^2$; we report $\sigma_0$ against this realized variance rather than as a uniform per-entry value.

\subsection{Quantum Circuit Construction and Execution}\label{subsec:qpu-execution}

At each iteration, the ansatz of Equation~\eqref{eq:ucj} is instantiated from the current $(t_1,t_2)$ as a spin-balanced UCJ operator with a single repetition ($n_{\mathrm{reps}}=1$). 
The LUCJ restriction is applied: intra-spin ($\alpha\alpha$, $\beta\beta$) interactions are restricted to the nearest-neighbor chain $\{(p,p+1) : 0\le p<11\}$, and inter-spin ($\alpha\beta$) interactions to the diagonal pairs $\{(p,p) : p \in \{0,4,8\}\}$, matching the connectivity-aware construction in Section~\ref{subsec:lucj}.
The circuit prepares the HF reference under a Jordan--Wigner encoding on $2\times 12=24$ qubits, applies the UCJ layer, and measures all qubits in the computational basis.

Before execution, each circuit is transpiled at the highest available optimization level to the target backend's native gate set and topology, with \texttt{ffsim.\allowbreak qiskit.\allowbreak PRE\_\allowbreak INIT}---a fermionic-simulation-aware pre-initialization pass tailored to the UCJ structure---applied ahead of the generic passes to reduce two-qubit gates; this pass preserves number and spin symmetries and reduces SWAP overhead on restricted-connectivity devices. Transpiling the circuits built from nine converged runs' $t_2$ (the three baseline repetitions and three repetitions at each of $\sigma_0\in\{0.02,0.05\}$) against \texttt{ibm\_\allowbreak marrakesh}'s live topology, enabling this pass consistently reduces the two-qubit (CZ) gate count by $35$--$38\%$ ($36\%$ on average, across all nine); two-qubit depth is less consistent, ranging from a small increase to a $32\%$ reduction across the same nine configurations, reflecting the transpiler's own layout and routing choices rather than a direct effect of the pass itself.

Dynamical decoupling (XY4) is enabled to mitigate idle-qubit decoherence, and randomized twirling is applied to gates and measurements to suppress coherent bias and device variability, following established superconducting-hardware practice. Qubit layout and the transpiler's random seed are left to Qiskit's automatic selection at every iteration, rather than pinned to a fixed physical subset or a fixed seed; Section~\ref{sec:disc} discusses this as a possible additional source of the run--to--run dispersion reported in Section~\ref{subsec:eval-remote}.

\section{Evaluation}\label{sec:eval}
We validate the closed-loop pipeline on a production supercomputer connected to a
real superconducting quantum processor in the cloud.
Section~\ref{subsec:eval-platform} describes the two computational infrastructures and the software
stack that implements them. 
Section~\ref{subsec:eval-config} fixes the loop configuration and the classical baselines against which the closed loop is measured.
Section~\ref{subsec:eval-metrics} defines the accuracy and wall-time metrics used throughout. 
Sections~\ref{subsec:eval-remote} and~\ref{subsec:eval-perturbation} report results for the minimal update rule of Equation~\eqref{eq:t2-blend} and for its
exploration-augmented extension of Equation~\eqref{eq:t2-blend-explore}, respectively.

\subsection{Experimental Platform}\label{subsec:eval-platform}
We have run all the experiments on the \texttt{ilk} partition of the CESGA supercomputer Qmio\footnote{\url{https://cesga-docs.gitlab.io/qmio-user-guide/index.html}}, each node equipped with two Intel Xeon Gold 6338 CPUs for a total of 64 cores/node and $\approx$1~TiB of RAM.
The quantum circuits are submitted via the IBM Quantum Cloud runtime sampler to the Heron r2 device \texttt{ibm\_\allowbreak marrakesh}\footnote{\url{https://quantum.cloud.ibm.com/computers?system=ibm_marrakesh}}. 

\paragraph{Classical stage.} The classical stage runs on a single node under SLURM,
with 16 MPI ranks and 4 OpenMP threads per rank. The distributed Davidson
diagonalization of Section~\ref{subsec:sqd} is performed with the SBD
library~\cite{Shirakawa2026SBD}, which partitions this allocation into three orthogonal
sub-communicators---sized 4, 2, and 2 along the $\alpha$-determinant,
$\beta$-determinant, and task dimensions, respectively---whose product matches the 16
available ranks. The configuration-recovery and subspace-selection stages that precede
diagonalization are fixed-duration steps: they reproduce the timing profile of a
companion malleable-jobs baseline and neither filter nor reweight $\mathcal{P}_k$, so
they preserve the containment argument of Section~\ref{subsec:closed-loop-update}.
They account for the gap between $t_\text{cls}$ (classical-stage time) and $t_\text{diag}$ (diagonalization time) reported in
Section~\ref{subsec:eval-remote}, at most a few percent of $t_\text{total}$, and are
therefore not a material component of the cost breakdown.

\paragraph{Quantum stage.} The quantum stage submits circuits to the QPU
\texttt{ibm\_\allowbreak marrakesh} through a Qiskit Runtime session. The device exposes $156$
programmable qubits over $332$ physical qubits, comfortably covering the $24$-qubit
circuit of Equation~\eqref{eq:ucj}; at the time of our runs, its median two-qubit (CZ)
error was $3.32\times10^{-3}$, median readout error $1.05\times10^{-2}$, and median
$T_1$/$T_2$ coherence times $150.06$/$76.28$~\si{\micro\second}.
Section~\ref{subsec:qpu-execution} describes the execution controls applied to every
circuit (dynamical decoupling, twirling, transpilation). The backend returns
measurement outcomes as shot-count histograms; we expand each observed bitstring
according to its multiplicity to form the raw sample set $\widetilde{\mathcal{X}}_k$,
which feeds pool accumulation (Equation~\eqref{eq:pool-accumulation}) and the SQD
diagonalization of Equation~\eqref{eq:projected-h}.

Figure~\ref{fig:iteration-timeline} illustrates this deployment for a single iteration: both the classical and the quantum stage execute on the same allocation, and the only step that leaves it is the Qiskit Runtime call itself. This is easy to miss from Figure~\ref{fig:pipeline-overview} alone, since that figure groups steps by stage rather than by where they run---the quantum stage's amplitude update and circuit construction are local computation.

\input{fig_iteration_timeline}

\subsection{Loop Configuration and Classical Baselines}\label{subsec:eval-config}

All runs use a single ansatz repetition ($n_\text{reps}=1$) and $1{,}024$ shots per
circuit at every iteration. The carryover hyperparameter of
Equation~\eqref{eq:t2-blend} is fixed at $\gamma=0.5$; neither $\gamma$ nor
$n_\text{reps}$ was tuned against the CASCI reference, so no part of the reported
accuracy is attributable to a hyperparameter search of any kind. The outer loop is
bounded to \texttt{max\_iter\_qc}$=25$ iterations, with \texttt{min\_iter\_qc}$=5$ before
the convergence check of Equation~\eqref{eq:convergence} is applied, using
$\varepsilon = 10^{-4}$~Ha. The inner SQD diagonalization of
Equation~\eqref{eq:projected-h} is itself bounded to 15 Davidson iterations per call.
Configurations are named after these two settings: \texttt{s1024\_it15} denotes
$1{,}024$ shots per circuit and a 15-iteration cap on the inner Davidson solver. This
inner bound is distinct both from \texttt{max\_iter\_qc}, the outer loop's own bound,
and from the outer iteration at which a repetition converges.

The classical baselines against which the closed loop is evaluated---RHF, MP2, CCSD,
CCSD(T), and the CASCI reference in the same CAS(12e,12o) active space---are computed
once, independently from the closed loop. 
At the equilibrium bond length used throughout this work, the CCSD calculation of Section~\ref{subsec:active-space} reaches a converged stationary point,
with a T1 diagnostic of $0.067$; this value lies above the conventional $0.02$ threshold
associated with multireference character, so CCSD's numerical convergence at this
specific geometry does not by itself indicate that the reference determinant is a good
approximation to the ground state. The CASCI reference energy used throughout this
section is
\begin{equation}\label{eq:casci-ref}
    E_\text{ref} = \num{-2064.459223}~\text{Ha}.
\end{equation}

\subsection{Metrics}\label{subsec:eval-metrics}

We evaluate the closed loop along two axes: accuracy against the CASCI reference of
Equation~\eqref{eq:casci-ref} as a function of wall time invested, and where that wall
time is spent.

\paragraph{Wall time.} At each iteration $k$ we measure the wall time of that iteration,
$t_\text{step}^{(k)}$, from circuit construction to the amplitude update of
Equation~\eqref{eq:t2-blend}. This step time splits into two dominant components. The
first, $t_\text{cls}^{(k)}$, is the classical-stage time spent on configuration recovery,
subspace selection, the diagonalization of Equation~\eqref{eq:projected-h}, and
generation of the next iteration's circuit parameters; within it, $t_\text{diag}^{(k)}$
denotes the diagonalization time alone, its dominant cost. The second,
$t_\text{wait}^{(k)}$, is the complementary quantum-stage idle wait: the time the
classical allocation spends blocked on the QPU call, including queue, network
round-trip, and backend execution. These two components sum to $t_\text{step}^{(k)}$ up
to a small residual from instrumentation overhead, under $0.03\%$ of
$t_\text{step}^{(k)}$ in practice.

Summing $t_\text{step}^{(k)}$ over all iterations of a repetition provides its total wall
time, $t_\text{total} = \sum_{k} t_\text{step}^{(k)}$, measured from the first iteration
to that at which Equation~\eqref{eq:convergence} is satisfied or
\texttt{max\_iter\_qc} is reached. The partial sum up to iteration $k$,
$t_\text{cum}^{(k)} = \sum_{j=0}^{k} t_\text{step}^{(j)}$, is the cumulative wall time
used as the horizontal axis of Figure~\ref{fig:convergence-remote} and
Table~\ref{tab:precision-trajectory-prec_20260809}. The share of $t_\text{total}$ that
the allocation spends idle on the quantum stage is the quantum idle fraction,
$f_\text{idle} = \sum_{k} t_\text{wait}^{(k)} \big/ \sum_{k} t_\text{step}^{(k)}$.

\paragraph{Accuracy.} We report the deviation of the closed-loop energy at iteration $k$
from the CASCI reference $E_\text{ref}$, $\delta^{(k)} = E^{(k)} - E_\text{ref}$, where
$E^{(k)}$ is the energy the SBD library~\cite{Shirakawa2026SBD} returns from
diagonalizing Equation~\eqref{eq:projected-h} at iteration $k$; the tables [\ref{tab:precision-trajectory-prec_20260809}, \ref{tab:precision-time-perturbation}] list this same quantity as $E_\text{SBD}$. This deviation is distinct from
$|E^{(k)}-E^{(k-1)}|$ of Equation~\eqref{eq:convergence}, the loop's own internal
stopping criterion, which never references $E_\text{ref}$: a repetition can satisfy the
latter---and stop---without $\delta^{(k)}$ being within chemical accuracy of CASCI. The
tables generated by our analysis pipeline label $\delta^{(k)}$ as ``$\Delta E$''; we use
$\delta^{(k)}$ here to keep this external accuracy measure typographically distinct from
Equation~\eqref{eq:convergence}'s internal criterion. From $\delta^{(k)}$, we further
derive the time to chemical accuracy,
$t_\text{chem} = \min\{t_\text{cum}^{(k)} : |\delta^{(k)}| \le 1.5936~\text{mHa}\}$: the
cumulative wall time at which $|\delta^{(k)}|$ first falls within the standard
chemical-accuracy threshold of 1~kcal/mol, reported as not reached (n.r.) if this never
occurs within \texttt{max\_iter\_qc}.

\paragraph{Repetitions and Dispersion.} Because the sampled bitstrings, and therefore the
accumulated pool $\mathcal{P}_k$ of Equation~\eqref{eq:pool-accumulation}, differ among
independent executions of the same configuration, we execute three independent
repetitions of every configuration end to end against \texttt{ibm\_\allowbreak marrakesh} under
identical settings, 
so that run--to--run behavior can be separated from single-run statistical
fluctuations. 
Whenever we pool a quantity---most often $t_\text{total}$ or
$t_\text{wait}$---over the repetitions of a configuration, we report its dispersion as
the coefficient of variation ($\mathrm{CV}$), the sample standard deviation across repetitions divided by their mean. 
Being independent of the quantity's units, $\mathrm{CV}$ lets us compare how tightly, say, $t_\text{total}$
and $t_\text{wait}$, cluster around their respective means on the same scale.

\subsection{Accuracy and Wall-Time Breakdown}\label{subsec:eval-remote}

First row of Table~\ref{tab:precision-time-perturbation} (baseline) summarizes the three repetitions of configuration \texttt{s1024\_it15}, pooled as mean $\pm$ standard deviation over $t_\text{total}$ and $\delta^{(k_\text{final})}$. All three satisfy the convergence
criterion of Equation~\eqref{eq:convergence}, at iteration 15, 20, and 15, respectively,
despite identical configuration: because each repetition samples an independent bitstring
set from the QPU, the pool $\mathcal{P}_k$ that triggers convergence differs among runs,
and so does the iteration at which it is reached. The mean deviation from the CASCI
reference is $\delta = 2.85\pm0.60$~mHa---a factor of $1.6$~times tighter on average than
the CCSD(T) baseline error of $4.629$~mHa on the same active space, despite the closed
loop performing no orbital optimization or parameter search of its own. The final
energies agree across repetitions to within $1.08$~mHa of one another, indicating that
the minimal update rule of Section~\ref{subsec:closed-loop-update} reproduces a consistent
energy region across independent, stochastically distinct QPU samplings, rather than a
single fortunate run.

\begin{table}[htbp]
  \centering
  \caption{Accuracy versus time for the closed-loop SQD workflow on Cr$_2$/STO-3G,
  CAS(12e,12o), configuration \texttt{s1024\_it15} on \texttt{ibm\_\allowbreak marrakesh}, with and
  without the exploration-augmented update of Equation~\eqref{eq:t2-blend-explore}. Mean
  $\pm$ sample standard deviation over $n=3$ independent repetitions for every
  configuration shown.}
  \label{tab:precision-time-perturbation}
  \resizebox{\columnwidth}{!}{
  \begin{tabular}{@{}lrrrr@{}}
    \toprule
    Configuration & $E_{\mathrm{SBD}}$ (\si{\hartree}) & $\delta$ (\si{\milli\hartree}) & $t_{\mathrm{total}}$ (\si{\second}) & $|\mathcal{P}|$ (strings) \\
    \midrule
    Baseline & \num{-2064.456375} $\pm$ \num{0.000603} & \num{2.85} $\pm$ \num{0.60} & \num{8470.7} $\pm$ \num{1230.0} & 806 \\
    $0.02$ & \num{-2064.457164} $\pm$ \num{0.000310} & \num{2.06} $\pm$ \num{0.31} & \num{9064.1} $\pm$ \num{1559.8}  & 853 \\
    $0.05$ & \num{-2064.456953} $\pm$ \num{0.000641} & \num{2.27} $\pm$ \num{0.64} & \num{10018.1} $\pm$ \num{2528.5} & 852 \\
    \bottomrule
  \end{tabular}
  }
\end{table}

\begin{figure*}[t]
    \centering
    \includegraphics[width=0.95\textwidth]{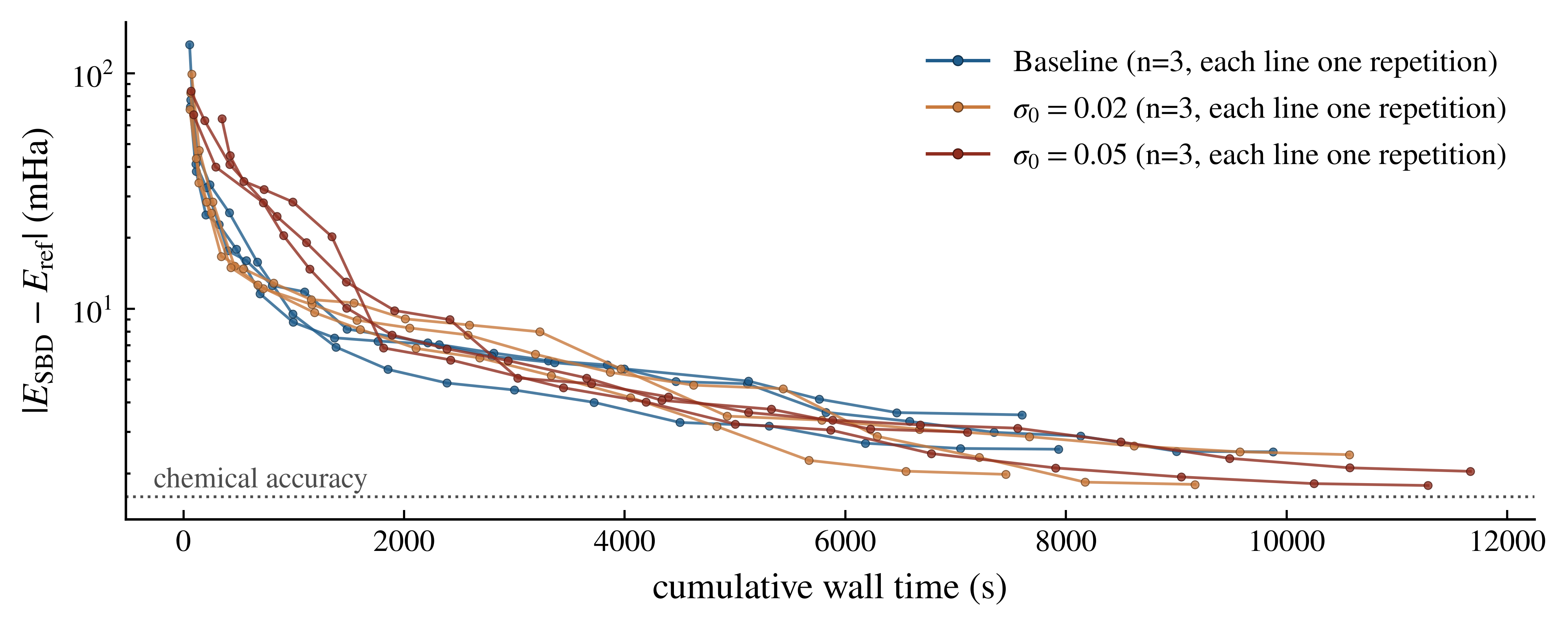}
    \caption{$|\delta^{(k)}|$ against cumulative wall time $t_\text{cum}^{(k)}$ for \texttt{s1024\_it15} on \texttt{ibm\_\allowbreak marrakesh}. Each line represents a repetition for the different configurations. The dotted line marks the $1.5936$~mHa chemical-accuracy threshold.}
    \label{fig:convergence-remote}
\end{figure*}

Figure~\ref{fig:convergence-remote} depicts $|\delta^{(k)}|$ against $t_\text{cum}^{(k)}$ for each repetition individually grouped by the baseline and the two exploration-augmented variants, shown alongside it for comparison.
While Table~\ref{tab:precision-trajectory-prec_20260809} reports the baseline trajectory step by step, showing that from iteration 16 onward only the longest-running repetition (repetition~2) contributes, since repetitions~1 and~3 already converged and stopped at step~15; the rows for steps 16--20 therefore report that single run's value with no dispersion, not agreement across all three repetitions.

\input{fig_rigid_baseline}
\begin{table}[htbp]
  \centering
  \caption{Convergence of the closed loop for configuration \texttt{s1024\_it15} baseline.
  $\dim\mathcal{S}$ is the dimension of the sampled subspace of
  Equation~\eqref{eq:tensor-subspace} diagonalized at that step.}
  \label{tab:precision-trajectory-prec_20260809}
  \resizebox{\columnwidth}{!}{
  \begin{tabular}{@{}lrrrr@{}}
    \toprule
    Step & $\dim\mathcal{S}$ & $E_{\mathrm{SBD}}$ (\si{\hartree}) & $\delta$ (\si{\milli\hartree}) & $t_{\mathrm{cum}}$ (\si{\second}) \\
    \midrule
    \num{0} & \num{26250} & \num{-2064.365473} $\pm$ \num{0.033432} & \num{93.75} $\pm$ \num{33.43} & \num{61.0} $\pm$ \num{5.0} \\
    \num{1} & \num{82102} & \num{-2064.417576} $\pm$ \num{0.003563} & \num{41.65} $\pm$ \num{3.56} & \num{118.8} $\pm$ \num{8.8} \\
    \num{2} & \num{152580} & \num{-2064.428757} $\pm$ \num{0.004705} & \num{30.47} $\pm$ \num{4.70} & \num{217.1} $\pm$ \num{19.9} \\
    \num{3} & \num{216958} & \num{-2064.437227} $\pm$ \num{0.004017} & \num{22.00} $\pm$ \num{4.02} & \num{379.4} $\pm$ \num{51.1} \\
    \num{4} & \num{270327} & \num{-2064.442655} $\pm$ \num{0.001175} & \num{16.57} $\pm$ \num{1.17} & \num{573.1} $\pm$ \num{95.2} \\
    \num{5} & \num{328209} & \num{-2064.448020} $\pm$ \num{0.001560} & \num{11.20} $\pm$ \num{1.56} & \num{829.5} $\pm$ \num{149.6} \\
    \num{6} & \num{382367} & \num{-2064.450071} $\pm$ \num{0.002487} & \num{9.15} $\pm$ \num{2.49} & \num{1157.4} $\pm$ \num{200.4} \\
    \num{7} & \num{435924} & \num{-2064.452136} $\pm$ \num{0.001393} & \num{7.09} $\pm$ \num{1.39} & \num{1567.3} $\pm$ \num{252.8} \\
    \num{8} & \num{461094} & \num{-2064.452790} $\pm$ \num{0.001384} & \num{6.43} $\pm$ \num{1.38} & \num{2121.6} $\pm$ \num{323.3} \\
    \num{9} & \num{489924} & \num{-2064.453276} $\pm$ \num{0.001295} & \num{5.95} $\pm$ \num{1.29} & \num{2705.1} $\pm$ \num{349.7} \\
    \num{10} & \num{521443} & \num{-2064.453758} $\pm$ \num{0.001297} & \num{5.47} $\pm$ \num{1.30} & \num{3298.7} $\pm$ \num{457.1} \\
    \num{11} & \num{544874} & \num{-2064.454267} $\pm$ \num{0.001462} & \num{4.96} $\pm$ \num{1.46} & \num{3932.9} $\pm$ \num{599.5} \\
    \num{12} & \num{565876} & \num{-2064.454595} $\pm$ \num{0.001321} & \num{4.63} $\pm$ \num{1.32} & \num{4757.6} $\pm$ \num{797.9} \\
    \num{13} & \num{585556} & \num{-2064.455314} $\pm$ \num{0.001128} & \num{3.91} $\pm$ \num{1.13} & \num{5467.4} $\pm$ \num{895.5} \\
    \num{14} & \num{606036} & \num{-2064.455563} $\pm$ \num{0.001127} & \num{3.66} $\pm$ \num{1.13} & \num{6206.2} $\pm$ \num{992.0} \\
    \num{15} & \num{618774} & \num{-2064.455986} $\pm$ \num{0.000612} & \num{3.24} $\pm$ \num{0.61} & \num{7118.5} $\pm$ \num{1135.1} \\
    \num{16} & \num{599076} & \num{-2064.455898} & \num{3.33} & \num{6580.6} \\
    \num{17} & \num{608400} & \num{-2064.456236} & \num{2.99} & \num{7346.5} \\
    \num{18} & \num{620944} & \num{-2064.456344} & \num{2.88} & \num{8132.3} \\
    \num{19} & \num{657721} & \num{-2064.456742} & \num{2.48} & \num{9002.4} \\
    \num{20} & \num{660969} & \num{-2064.456755} & \num{2.47} & \num{9878.2} \\
    \bottomrule
  \end{tabular}
  }
\end{table}

Extrapolating the slowing convergence rate of
Table~\ref{tab:precision-trajectory-prec_20260809} against the growing diagonalization
cost of Equation~\eqref{eq:tensor-subspace}, reaching the $1.5936$~mHa chemical-accuracy
threshold ($t_\text{chem}$) for this configuration would require substantially more QPU
budget than allocated to this study; none of the three repetitions reaches it within
\texttt{max\_iter\_qc}.

Pooled over the three repetitions, $t_\text{total}$ has a coefficient of variation of
$14.5\%$ (mean $8470.7$~s, sd $1230.0$~s); its two components disperse very differently,
with $t_\text{wait}$ (driving $f_\text{idle}$) reaching $\mathrm{CV}=74.5\%$ against
$23.0\%$ for the classical stage and $23.4\%$ for diagonalization alone. Individually,
repetitions~1 and~2 spend $5.6\%$ and $7.5\%$ of $t_\text{total}$ idle on the quantum
stage ($f_\text{idle}$), consistent with a lightly loaded cloud queue, while
repetition~3 spends $24.8\%$---a more than fourfold increase attributable to cloud-side
queuing and network round-trip on $t_\text{wait}$, since the loop configuration is
otherwise identical across repetitions. As Section~\ref{subsec:qpu-execution} notes,
neither qubit layout nor transpiler seed is pinned, so the transpiled circuit itself can
differ slightly among repetitions; this would act on gate counts and, through the
sampled pool, on $t_\text{diag}$, rather than on $t_\text{wait}$ specifically. The spread
in $t_\text{wait}$, not in the classical stage, is what drives most of the dispersion in
$t_\text{total}$; it reflects the queuing behavior of the remote execution path itself
rather than any property of the closed-loop algorithm, and with only three repetitions
executed under the current QPU budget, we report it as an observed range rather than as a
characterized distribution.

Across all three repetitions, the classical stage dominates $t_\text{total}$
($75$--$94\%$), and within it, $t_\text{diag}$ alone accounts for $71$--$91\%$ of
$t_\text{total}$: a direct consequence of the monotonic pool accumulation of
Equation~\eqref{eq:pool-accumulation}, under which the diagonalized subspace $S_k$ of
Equation~\eqref{eq:tensor-subspace}---and therefore the dominant cost of
Equation~\eqref{eq:projected-h}---grows quadratically with every iteration and is never
reset. By the iteration at which each repetition converges, the accumulated pool covers
$84$--$90\%$ of the $924$ single--spin--sector strings admitted by the CAS(12e,12o) active
space, and the resulting $S_k$ spans $71$--$80\%$ of the full $853{,}776$-determinant
space of Equation~\eqref{eq:cr2-hilbert}, substantial coverage reached without ever
discarding a previously sampled configuration.

Figure~\ref{fig:rigid-baseline} resolves these aggregates per iteration. Within each iteration the allocation first blocks on the quantum stage and then runs the classical stage, so the 64 reserved cores drop to a single polling process for $t^{(k)}_\mathrm{wait}$ (Figure~\ref{fig:rigid-baseline}a). Diagonalization time grows as $|\mathcal{P}_k|^{3.7}$ once the pool exceeds 400 strings (Figure~\ref{fig:rigid-baseline}b), steeper than the $|\mathcal{P}_k|^{2}$ growth of $\dim S_k$ alone. Per-iteration QPU waits have a median of 24~s and a P90 of 95~s over the 53 baseline iterations (Figure~\ref{fig:rigid-baseline}c); the three waits above 300~s all occur in repetition~3 and account for 69\% of its idle time. In reserved resources, the three repetitions leave 8, 13, and 33 of 141, 176, and 135 core-hours idle (Figure~\ref{fig:rigid-baseline}d).

The QPU wait itself is dominated by the remote service (Figure~\ref{fig:hpc-metrics}a). IBM turnaround, queue plus execution, takes 46--88\% of each run's total wait and varies the most across runs; the Qiskit Runtime client adds a near-constant ${\approx}10$~s per call (median), subprocess launch and file polling ${\approx}3$~s, and local amplitude update, circuit construction, and transpilation under 1~s. The file-based coupling between stages therefore costs little next to the remote path. Each QPU call also contributes fewer new strings as the pool fills: from ${\approx}160$ at $k=0$ to fewer than 10 by iteration 13--17 (Figure~\ref{fig:hpc-metrics}b), while 22--41\% of shots survive post-selection throughout. Combined with the growing diagonalization cost, the marginal cost of accuracy rises by five orders of magnitude, from ${\sim}10^{-2}$ core-hours per mHa in the first iterations to $10^{2}$--$10^{3}$ in the last ones (Figure~\ref{fig:hpc-metrics}c). This is the quantitative case for the pool truncation discussed in Section~\ref{sec:disc}, and the per-iteration profile a malleable policy can act on: the classical stage needs the full node only after the pool has grown, and the QPU path is idle time with a heavy tail.

\input{fig_hpc_metrics}

\subsection{Exploration-Augmented Variant}\label{subsec:eval-perturbation}

We evaluate the amplitude update of Equation~\eqref{eq:t2-blend-explore} on \texttt{ibm\_\allowbreak marrakesh} under two perturbation scales, $\sigma_0 \in \{0.02, 0.05\}$, with $\rho = 0.1$ in the schedule of Equation~\eqref{eq:pert-schedule} and three independent repetitions per scale, all other settings identical to Section~\ref{subsec:eval-remote}.

Pooled over every iteration of all three repetitions, $\|t_2\|_2 \in [0.708, 0.875]$ at
$\sigma_0 = 0.02$ and $\|t_2\|_2 \in [0.754, 1.361]$ at $\sigma_0 = 0.05$; the
perturbation transiently inflates the norm in the first few iterations, before it settles
back toward the unperturbed scale. Comparing the two ranges isolates the magnitude the
perturbation actually reaches: at $\sigma_0 = 0.05$, it raises the peak amplitude norm by
roughly $0.49$ over the unperturbed maximum, so early in the trajectory $\|\eta_k\|_2$ is
of order half of $\|t_2\|_2$ itself, rather than the few percent that comparing the
per-entry scale $\sigma_0$ against $\|t_2\|_2$ would suggest.

The two scales do not produce a distinguishable outcome: $\delta = 2.06\pm0.31$~mHa at
$\sigma_0=0.02$ against $\delta = 2.27\pm0.64$~mHa at $\sigma_0=0.05$ ($n=3$ each), a
difference smaller than the standard deviation within either group.
Table~\ref{tab:precision-time-perturbation} therefore reports both configuration scales (rows 2 and 3), each pooled over its own $n=3$ independent repetitions, alongside the unperturbed
baseline (row 1).

Neither scale is distinguishable from the baseline either: $\delta$ at $\sigma_0=0.02$ and
at $\sigma_0=0.05$ both differ from the baseline's $2.85\pm0.60$~mHa by less than the
baseline's own standard deviation, and the same holds for $t_\text{total}$. Pooling all
six repetitions across both scales gives $\delta = 2.16\pm0.46$~mHa and
$t_\text{total} = 9541.1\pm1950.3$~s---numerically lower and higher than the baseline's
$2.85\pm0.60$~mHa and $8470.7\pm1230.0$~s, respectively---but in both cases the difference
remains smaller than the pooled standard deviation, so neither comparison is statistically
distinguishable given the available $n$. As with the baseline, none of the six repetitions reaches the $1.5936$~mHa chemical-accuracy threshold within \texttt{max\_iter\_qc}, so $t_\text{chem}$ is not reached (n.r.).

Figure~\ref{fig:convergence-remote} overlays these six repetitions (in red) on the three baseline repetitions (in blue); every line is one repetition's own trajectory, with no averaging within or across the two groups, so neither the count of repetitions still running nor a change in what is being averaged is a property a reader needs to track while reading it. Table~\ref{tab:precision-trajectory-perturbation} reports the same six repetitions pooled into a step-by-step trajectory instead, mirroring Table~\ref{tab:precision-trajectory-prec_20260809} for the baseline; from step 14 onward, fewer repetitions remain active in that pooled table (five at step 14, four at steps 15--16, and two at steps 17--18) as individual runs satisfy Equation~\eqref{eq:convergence} and stop, so the narrowing dispersion reported there reflects the shrinking sample composition rather than tighter agreement.

\begin{table}[htbp]
  \centering
  \caption{Convergence of the closed loop under the exploration-augmented update of
  Equation~\eqref{eq:t2-blend-explore} ($\sigma_0\in\{0.02,0.05\}$), pooled over the $n=6$
  repetitions still active at each step (six up to step 13, then 5, 4, 4, 2, 2). $\dim\mathcal{S}$ is the dimension of the sampled subspace diagonalized at
  that step.}
  \label{tab:precision-trajectory-perturbation}
  \resizebox{\columnwidth}{!}{
  \begin{tabular}{@{}lrrrr@{}}
    \toprule
    Step & $\dim\mathcal{S}$ & $E_{\mathrm{SBD}}$ (\si{\hartree}) & $\delta$ (\si{\milli\hartree}) & $t_{\mathrm{cum}}$ (\si{\second}) \\
    \midrule
    \num{0} & 30780 & \num{-2064.381546} $\pm$ \num{0.013296} & \num{77.68} $\pm$ \num{13.30} & \num{117.4} $\pm$ \num{113.6} \\
    \num{1} & 101303 & \num{-2064.413816} $\pm$ \num{0.009707} & \num{45.41} $\pm$ \num{9.71} & \num{216.8} $\pm$ \num{118.1} \\
    \num{2} & 180958 & \num{-2064.428160} $\pm$ \num{0.005792} & \num{31.06} $\pm$ \num{5.79} & \num{402.8} $\pm$ \num{201.0} \\
    \num{3} & 256314 & \num{-2064.438556} $\pm$ \num{0.006710} & \num{20.67} $\pm$ \num{6.71} & \num{619.6} $\pm$ \num{238.1} \\
    \num{4} & 330224 & \num{-2064.442255} $\pm$ \num{0.006114} & \num{16.97} $\pm$ \num{6.11} & \num{865.1} $\pm$ \num{251.4} \\
    \num{5} & 397789 & \num{-2064.446520} $\pm$ \num{0.003972} & \num{12.70} $\pm$ \num{3.97} & \num{1244.9} $\pm$ \num{249.8} \\
    \num{6} & 455354 & \num{-2064.450483} $\pm$ \num{0.001486} & \num{8.74} $\pm$ \num{1.49} & \num{1658.4} $\pm$ \num{284.6} \\
    \num{7} & 501424 & \num{-2064.451310} $\pm$ \num{0.001705} & \num{7.91} $\pm$ \num{1.71} & \num{2155.2} $\pm$ \num{339.6} \\
    \num{8} & 543510 & \num{-2064.452773} $\pm$ \num{0.001669} & \num{6.45} $\pm$ \num{1.67} & \num{2781.8} $\pm$ \num{483.7} \\
    \num{9} & 581606 & \num{-2064.453547} $\pm$ \num{0.001599} & \num{5.68} $\pm$ \num{1.60} & \num{3442.6} $\pm$ \num{543.4} \\
    \num{10} & 610107 & \num{-2064.454373} $\pm$ \num{0.001677} & \num{4.85} $\pm$ \num{1.68} & \num{4147.4} $\pm$ \num{592.0} \\
    \num{11} & 641997 & \num{-2064.455244} $\pm$ \num{0.000971} & \num{3.98} $\pm$ \num{0.97} & \num{4956.0} $\pm$ \num{648.0} \\
    \num{12} & 663766 & \num{-2064.456019} $\pm$ \num{0.000834} & \num{3.20} $\pm$ \num{0.83} & \num{5820.6} $\pm$ \num{641.5} \\
    \num{13} & 681242 & \num{-2064.456457} $\pm$ \num{0.000562} & \num{2.77} $\pm$ \num{0.56} & \num{6718.6} $\pm$ \num{727.7} \\
    \num{14} & 700626 & \num{-2064.456735} $\pm$ \num{0.000577} & \num{2.49} $\pm$ \num{0.58} & \num{7588.3} $\pm$ \num{883.0} \\
    \num{15} & 719566 & \num{-2064.456916} $\pm$ \num{0.000563} & \num{2.31} $\pm$ \num{0.56} & \num{8645.7} $\pm$ \num{1121.1} \\
    \num{16} & 733618 & \num{-2064.457098} $\pm$ \num{0.000411} & \num{2.13} $\pm$ \num{0.41} & \num{9637.4} $\pm$ \num{1153.0} \\
    \num{17} & 735362 & \num{-2064.456932} $\pm$ \num{0.000254} & \num{2.29} $\pm$ \num{0.25} & \num{10073.8} $\pm$ \num{705.4} \\
    \num{18} & 749992 & \num{-2064.457003} $\pm$ \num{0.000255} & \num{2.22} $\pm$ \num{0.26} & \num{11117.1} $\pm$ \num{776.1} \\
    \bottomrule
  \end{tabular}
  }
\end{table}

Within the tested range, the exploration-augmented update of
Equation~\eqref{eq:t2-blend-explore} neither degrades nor demonstrably improves
convergence relative to the purely exploitative rule of Equation~\eqref{eq:t2-blend} on
this active space. Distinguishing a genuine effect of $\eta_k$ from QPU sampling
variability would require more repetitions per $\sigma_0$ than the available budget
allowed.

What Equation~\eqref{eq:pert-construction} does establish, independently of this null
comparison, is a constraint on how any doubles-amplitude perturbation must be built to
reach the ansatz of Equation~\eqref{eq:ucj} intact: in the symmetric pair-index layout of
Equation~\eqref{eq:t2-reshape}, not entrywise. This constraint follows from the ansatz
construction itself, not from Cr$_2$ or from the CAS(12e,12o) active space, and applies to
any LUCJ/UCJ instantiation regardless of the molecule. Whether the $\sigma_0$ and $\rho$ values
calibrated here transfer to a system with a different $t_2$ norm, and whether the update
rule's effectiveness generalizes beyond a single multireference benchmark, remain untested.

\section{Discussion}\label{sec:disc}

The results of Section~\ref{sec:eval} answer the question raised in Section~\ref{sec:intr} affirmatively for Cr$_2$, and each of their three properties also has a systems reading.

\emph{Accuracy and reproducibility.} With no orbital rotation and no parameter search, the minimal rule lands closer to the CASCI reference than CCSD(T), and independent repetitions, each sampling its own bitstrings and converging at a different iteration, agree to within the chemical-accuracy threshold (Section~\ref{subsec:eval-remote}). A purely exploitative rule thus suffices to steer stochastically distinct QPU samplings toward the same energy region. For systems research, this consistency is what makes regressions detectable: a change that degrades the sampled subspace appears as a shift in $\delta$ rather than disappearing into optimizer noise.

\emph{Diagonalization growth.} The price is that the subspace built by Equation~\eqref{eq:pool-accumulation} never shrinks, so $t_\text{diag}$ grows every iteration and dominates $t_\text{total}$, while the slowing convergence rate keeps chemical accuracy out of reach within \texttt{max\_iter\_qc} (Table~\ref{tab:precision-trajectory-prec_20260809}). Retaining every sampled configuration yields both the consistency above and this bound. The cost is also the other face of what gives the workflow a ground truth: the active space is small enough to diagonalize exactly, so $E_\text{ref}$ (Equation~\eqref{eq:casci-ref}) is a fixed number against which any change to the scheduler, the allocation, or the execution strategy is falsifiable.

\emph{External variability.} Run-to-run dispersion is driven by $t_\text{wait}$ rather than by the classical stage, and the fraction of wall time the allocation idles on the QPU varies severalfold across otherwise identical repetitions, which we attribute to cloud-side queuing; with three repetitions, we treat it as an observed range rather than a characterized distribution. This idle time is not a nuisance but the object of study: it is the resource waste that malleable job models and co-scheduling aim to recover, here measurable against a counterfactual rather than argued.

Together, these make the workflow an instrument and not only a result. A converged run needs a single node, 24 qubits, and a few hours, against the leadership-class pairing of prior closed-loop demonstrations~\cite{Shirakawa2025ClosedLoop}, and each iteration issues exactly one QPU call whose classical cost follows analytically from Equation~\eqref{eq:tensor-subspace}---the predictability a malleable-job policy needs to act on~\cite{rocco_2025}. Its scope is also its main limitation: 24 qubits on one node exercise the structure of a hybrid workload, not its scale, so the workflow is a control for validating mechanisms before carrying them to problems where no exact reference exists.

Three further limitations apply. The reference is exact only within its model: $E_\text{ref}$ is the CASCI energy of CAS(12e,12o) in the minimal STO-3G basis, so $\delta$ measures how far the loop is from the ground state of this active-space Hamiltonian, not from the complete-basis-set limit or the experimental Cr$_2$ binding curve, which require larger basis sets and dynamic correlation outside the active space~\cite{Larsson2022ChromiumDimer}. We keep this model because it makes the exact reference computable, which is what the systems use of the workflow requires. The update rule is purely exploitative: it refines amplitudes only from configurations already in $\mathcal{P}_k$, so the convergence plateau may reflect either the QPU budget or an earlier saturation of what is reachable from the CCSD/MP2/HF seed; the exploration-augmented update (Section~\ref{subsec:eval-perturbation}) produced no statistically distinguishable change within the tested $\sigma_0$ range, leaving this open. The evaluation also covers a single active space and a single QPU family, and its variability figures describe this cloud queue at execution time, not superconducting hardware in general.

Two extensions follow. Pool truncation or windowing would curb diagonalization growth when scaling to larger active spaces. And since the quantum stage submits the full 24-qubit UCJ circuit uncut, circuit-cutting frameworks such as DQR~\cite{Raigada2026DQR}, which split a circuit into fragments, dispatch them across heterogeneous HPC and QPU backends, and reconstruct the full-circuit result, would let the quantum stage run on narrower QPUs, either on one small backend or across several, while supplying the same $\widetilde{\mathcal{X}}_k$ to Equation~\eqref{eq:pool-accumulation} and leaving the closed-loop structure unchanged.

\section{Conclusions}\label{sec:conc}

We present a minimal closed-loop SQD workflow in which the entire feedback
mechanism reduces to a closed-form extraction of double-excitation amplitudes from
the previous iteration's CI coefficients, one carryover hyperparameter, and a
monotonically accumulated string pool---no parameter search, no orbital rotation, no
Hamiltonian re-optimization. We execute it end to end over nine hardware runs on
Cr$_2$ in a CAS(12e,12o) active space, pairing a CESGA allocation with a Heron r2
processor on the IBM Quantum Cloud service.

The evidence of Section~\ref{sec:eval} supports a narrow but useful claim: on this
benchmark, the elaborate machinery of prior closed-loop demonstrations is not what
the accuracy depends on. A purely exploitative rule steers stochastically distinct
QPU samplings into the same energy region, ahead of the CCSD(T) baseline, and a
bounded exploratory perturbation does not measurably improve on it. What does bind
is the cost of diagonalizing a subspace that grows quadratically with every
iteration and is never reset---the same choice that makes the rule reproducible.
Cost-aware pool truncation is therefore the first issue to address in scaling this
workflow to larger active spaces, and circuit cutting the first issue to address in
relaxing its qubit-width requirement.

Because that reference energy is exact and the loop adds no variance of its own, we
also offer the workflow as a correctness-checkable testbed---one node, 24 qubits,
hours per campaign---for the runtime and scheduling questions that HPC--QC raises.

\section*{Acknowledgements}
The authors want to express their gratitude to Andrés Vega for his helpful comments on the perturbations and to Petter Sandås for his unvaluable support when using DMR.

\section*{Declaration of generative AI and AI-assisted technologies in the manuscript preparation process}
During the preparation of this work the authors used an AI language model in order to polish the language of the manuscript. After using this tool, the authors reviewed and edited the content as needed and take full responsibility for the content of the published article.

\section*{CRediT authorship contribution statement}
\begin{itemize}
    \item Ricard S. Raigada-Garc\'ia: Software, Methodology, Investigation, Formal analysis, Validation, Writing - Original Draft.
    \item Sergio Iserte: Investigation, Conceptualization, Resources,  Writing - review \& editing.
    \item Íñigo Arejula Aisa: Software, Methodology.
    \item Annika Nel: Validation.
    \item Antonio J. Peña: Supervision, Funding acquisition, Writing – review \& editing.
\end{itemize}



\section*{Funding sources}

This work has been partially funded by: ``Barcelona Zettascale Laboratory (BZL)'' and ``QUANTUM ENIA project call -- Quantum Spain project'' backed by the Ministry of Economic Affairs and Digital Transformation of the Spanish Government and by the European Union through the Recovery, Transformation and Resilience Plan - NextGenerationEU, within the framework of the Digital Spain 2026 Agenda.

The work has been partially supported by the projects CEX2021-001148-S, and
PID2023-147979NB-C21 from the MCIN/AEI and MICI-
U/AEI /10.13039/501100011033 and by FEDER, UE, by the Departament de Recerca i Universitats de la Generalitat de Catalunya, research group MPDist (2025 SGR 00130).

Antonio J. Peña was partially supported by the
Ramón y Cajal fellowship RYC2020-030054-I funded by MCIN/A

Annika Nel was partially supported by a Joan Oró predoctoral grant from the Department of Research and Universities of the Government of Catalonia, co-funded by the European Social Fund Plus.

This research was made possible through the access granted by the Galician Supercomputing Center (CESGA) to its Qmio quantum computing infrastructure with funding from the European Union, through the Operational Programme Galicia 2014-2020 of ERDF\_REACT EU, as part of the European Union's response to the COVID-19 pandemic.

\section*{Data availability}
The project code is available at \url{https://github.com/ToroData/cr2-closed-loop-sqd}

\bibliographystyle{elsarticle-num}
\bibliography{references}

\end{document}

%% file: pipeline-diagram.tex
\begin{figure*}[t]
    \centering
    \resizebox{0.99\textwidth}{!}{
    \begin{tikzpicture}[
        font=\sffamily\small,
        block/.style={rectangle, draw, rounded corners=2pt, align=center,
                      minimum height=1.05cm, text width=4.6cm, fill=white, inner sep=6pt},
        seed/.style={rectangle, draw, rounded corners=2pt, align=center,
                     minimum height=0.9cm, text width=9.6cm, fill=gray!8, inner sep=6pt},
        decision/.style={diamond, draw, aspect=2.6, align=center, inner sep=2pt,
                         text width=4.6cm, fill=white},
        lane/.style={rectangle, draw, dashed, rounded corners=4pt, inner sep=0.35cm},
        procbox/.style={rectangle, draw, rounded corners=3pt, inner sep=0.28cm},
        netnode/.style={rectangle, draw=red!50, rounded corners=2pt, align=center,
                        minimum height=1.05cm, text width=3.6cm, fill=red, fill opacity=0.10,
                        inner sep=6pt, draw opacity=1},
        arrlbl/.style={font=\sffamily\scriptsize, align=center, fill=white, inner sep=1pt},
        ->, >=Stealth, thick,
    ]
    \node[seed] (seed) {\textbf{Step 0 -- classical seed (once, PySCF, Section~\ref{subsec:active-space})}\\
    RHF $\rightarrow$ CCSD/MP2/HF $(t_1,t_2^{(0)})$ $\rightarrow$ CAS(12e,12o) FCIDump};

    \node[block, below left=1.4cm and -1.6cm of seed] (orch) {\textbf{main.cpp orchestrator} (MPI)\\launches step $k$'s quantum stage\\polls for its result file};
    \node[block, below=0.65cm of orch] (sbd) {\textbf{SBD diagonalization}\\Davidson, $\hat H_S=\hat P_S\hat H\hat P_S$, $S=\mathcal{P}_k$ (Eq.~\eqref{eq:projected-h})\\\texttt{adet}$\times$\texttt{bdet}$\times$\texttt{task} sub-comms};
    \node[block, below=0.65cm of sbd] (rdm) {\textbf{RDM export}\\\texttt{1pRDM.txt}, \texttt{2pRDM.txt}\\carryover determinants};

    \node[block, below right=1.85cm and -1.2cm of seed] (ucj) {$t_2^{\mathrm{SCI}}$ \textbf{extraction} (Eq.~\eqref{eq:t2-extraction})\\$t_2^{(k)}$ \textbf{update} (Eq.~\eqref{eq:t2-blend-explore})\\build LUCJ/UCJ circuit (Eq.~\eqref{eq:ucj})};
    \node[block, below=2.6cm of ucj] (pool) {\textbf{Post-selection}\\particle-number filter\\$\mathcal{P}_k=\mathcal{P}_{k-1}\cup\widetilde{\mathcal{X}}_k$ (Eq.~\eqref{eq:pool-accumulation})};
    \node[netnode, right=3.4cm of $(ucj)!0.5!(pool)$, text opacity=1, text=black] (qpu) {\textbf{Qiskit Runtime Sampler}\\\texttt{ibm\_marrakesh} (Heron r2)\\1024 shots};

    \node[procbox, fit=(ucj)(pool), inner sep=0.32cm,
          label={[font=\sffamily\bfseries\scriptsize, yshift=-2pt]above:quantum\_circuit.py (detached subprocess, Section~\ref{subsec:qpu-execution})}] (qproc) {};

    \begin{scope}[on background layer]
    \node[lane, fit=(orch)(sbd)(rdm), label={[font=\sffamily\bfseries\small]above:Classical stage}] (classlane) {};
    \node[lane, fit=(qproc)(qpu), inner sep=0.35cm, label={[font=\sffamily\bfseries\small]above:Quantum stage}] (qlane) {};
    \end{scope}

    \draw (seed.south) -- ++(0,-0.3) -| (orch.north);
    \draw (seed.south) -- ++(0,-0.3) -| (ucj.north);
    \draw (orch) -- (sbd);
    \draw (sbd) -- (rdm);
    \draw[-{Stealth}] (ucj.east) to[out=0, in=90] node[arrlbl, pos=0.55, above] {submit circuit} (qpu.north);
    \draw[-{Stealth}, dashed] (qpu.south) to[out=270, in=0] node[arrlbl, pos=0.45, below] {measurement bitstrings} (pool.east);

    \draw[-{Stealth}] (pool.west) to[bend right=10] node[arrlbl, pos=0.5] {pool $\mathcal{P}_k$\\(bitstring file)} (orch.east);
    \draw[-{Stealth}] (rdm.east) to[bend right=6] node[arrlbl, pos=0.42] {\texttt{2pRDM.txt}} (ucj.west);
    \draw[-{Stealth}] (rdm.east) to[bend right=16] node[arrlbl, pos=0.68, yshift=5pt] {carryover dets} (pool.west);

    \node[decision, below=1.0cm of $(rdm)!0.5!(pool)$] (dec) {$|E^{(k)}-E^{(k-1)}|<\varepsilon$\\and $k\geq$ \texttt{min\_iter\_qc}? (Eq.~\eqref{eq:convergence})};
    \draw (rdm.south) |- (dec.west);
    \draw (pool.south) |- (dec.east);
    \node[block, below=0.9cm of dec, fill=gray!8] (stop) {stop, report $E^{(k)}$};
    \draw (dec) -- node[arrlbl] {yes} (stop);
    \draw[rounded corners] (dec.east) -| ($(qpu.east)+(1.1,0)$)
        node[arrlbl, pos=0.7, sloped] {no, $k\!\leftarrow\!k{+}1$} |- (ucj.east);

    \end{tikzpicture}
    }
    \caption[Data flow of the closed loop across iterations.]{Data flow of the closed loop across iterations. The classical stage and the quantum stage run as separate processes that exchange data only through files on a shared filesystem.}
    \label{fig:pipeline-overview}
    \Description{Flow diagram of the closed-loop quantum chemistry pipeline. A classical seed feeds a classical stage and a quantum stage. The classical stage runs SBD diagonalization and exports reduced density matrices and carryover determinants. The quantum subprocess builds a circuit, submits it to the IBM quantum processor, and post-selects measurement bitstrings into a determinant pool. The pool returns to the classical orchestrator for the next iteration. The process repeats until the energy change meets the convergence threshold, then reports the energy.}
\end{figure*}

%% file: fig_iteration_timeline.tex
\begin{figure*}[t]
  \centering
  \resizebox{\textwidth}{!}{%
  \begin{tikzpicture}[
      font=\sffamily\small, >=Stealth,
      seg/.style={draw=black!60, minimum height=1.0cm, align=center, inner sep=2pt, font=\sffamily\scriptsize},
      lanelbl/.style={align=right, anchor=east, font=\sffamily\small},
      brace/.style={decorate, decoration={brace, amplitude=5pt}, thick},
    ]
    \def\yN{0}      
    \def\yF{-1.55}  
    \def\yQ{-3.3}   
    \node[lanelbl] at (-0.25,\yN) {HPC allocation\\[-1pt]{\scriptsize 1 node, 16 MPI $\times$ 4 OMP}};
    \node[lanelbl] at (-0.25,\yF) {shared filesystem};
    \node[lanelbl] at (-0.25,\yQ) {IBM Quantum Cloud\\[-1pt]{\scriptsize \texttt{ibm\_marrakesh}, Heron r2}};
    \foreach \y in {\yN,\yF,\yQ} \draw[black!25] (0,\y) -- (17.6,\y);

    \node[seg, fill=blue!12, minimum width=2.2cm, anchor=west] (prep) at (0,\yN)
      {quantum stage (local)\\$t_2^{\mathrm{SCI}}$, blend $\gamma$\\build + transpile UCJ};
    \node[seg, fill=black!6, minimum width=4.4cm, anchor=west, pattern color=black!20] (idle) at (prep.east)
      {\textbf{allocation idle}\\blocked on QPU call\\($t^{(k)}_{\mathrm{wait}}$)};
    \node[seg, fill=blue!12, minimum width=1.6cm, anchor=west] (post) at (idle.east)
      {post-select\\$\mathcal{P}_k=\mathcal{P}_{k-1}\cup\widetilde{\mathcal{X}}_k$};
    \node[seg, fill=red!15, minimum width=7.2cm, anchor=west] (diag) at (post.east)
      {\textbf{SBD distributed Davidson} on $S_k=\mathcal{P}_k\otimes\mathcal{P}_k$\\sub-communicators $4\,(\alpha)\times2\,(\beta)\times2$ (task)\\cost grows with $\dim S_k=|\mathcal{P}_k|^2$ ($t^{(k)}_{\mathrm{diag}}$)};
    \node[seg, fill=red!15, minimum width=1.6cm, anchor=west] (rdm) at (diag.east)
      {RDM export\\conv.\ check};

    \path (idle.west) ++(0.2,0) coordinate (qa); \path (qa |- 0,\yQ) coordinate (qb);
    \node[seg, fill=orange!30, minimum width=4.0cm, anchor=west] (qpu) at (qb)
      {queue $\rightarrow$ execute 1024 shots\\(XY4 DD, twirling)};
    \draw[->, thick] (idle.south west -| qpu.north west) -- node[pos=0.72, left, font=\sffamily\scriptsize, align=right, fill=white, inner sep=1pt]{Qiskit Runtime\\Sampler} (qpu.north west);
    \draw[->, thick] (qpu.north east) -- node[pos=0.28, right, font=\sffamily\scriptsize, fill=white, inner sep=1pt]{bitstrings} (idle.south east -| qpu.north east);

    \node[seg, fill=white, minimum height=0.55cm, anchor=center] (f1) at (prep.center|-0,\yF) {\texttt{t\_amplitudes.npz}, \texttt{2pRDM.txt}};
    \node[seg, fill=white, minimum height=0.55cm, anchor=center] (f2) at (post.center|-0,\yF) {pool file};
    \node[seg, fill=white, minimum height=0.55cm, anchor=center] (f3) at (rdm.center|-0,\yF) {RDMs, carryover};
    \draw[->] (f1.north) -- (prep.south);
    \draw[->] (post.south) -- (f2.north);
    \draw[->] (rdm.south) -- (f3.north);
    \draw[->, dashed, black!50] (f3.east) -- ++(0.35,0) node[right, font=\sffamily\scriptsize, align=left]{next\\iteration};

    \draw[brace] (idle.north west) -- node[above=6pt, font=\sffamily\scriptsize, align=center]{quantum idle fraction $f_{\mathrm{idle}}$: $5.6$--$24.8\%$ of $t_{\mathrm{total}}$} (idle.north east);
    \draw[brace] (diag.north west) -- node[above=6pt, font=\sffamily\scriptsize, align=center]{$t_{\mathrm{diag}}$: $71$--$91\%$ of $t_{\mathrm{total}}$} (diag.north east);
    \draw[brace] ($(rdm.east |- 0,\yQ)+(0,-0.75)$) -- node[below=6pt, font=\sffamily\scriptsize]{one iteration, $t^{(k)}_{\mathrm{step}}$ (not to scale)} ($(prep.west |- 0,\yQ)+(0,-0.75)$);
  \end{tikzpicture}%
  }
  \caption{One iteration $k$ of the closed loop, by execution location (not to scale). Both stages run on the same allocation; only the Qiskit Runtime call leaves it, and the allocation idles until the bitstrings return. Stages exchange data only through files on the shared filesystem. Ranges are the per-repetition extremes of the three baseline repetitions (Section~\ref{subsec:eval-remote}).}
  \label{fig:iteration-timeline}
\end{figure*}

%% file: fig_rigid_baseline.tex
\begin{figure*}[t]
  \centering
  \includegraphics[width=\textwidth]{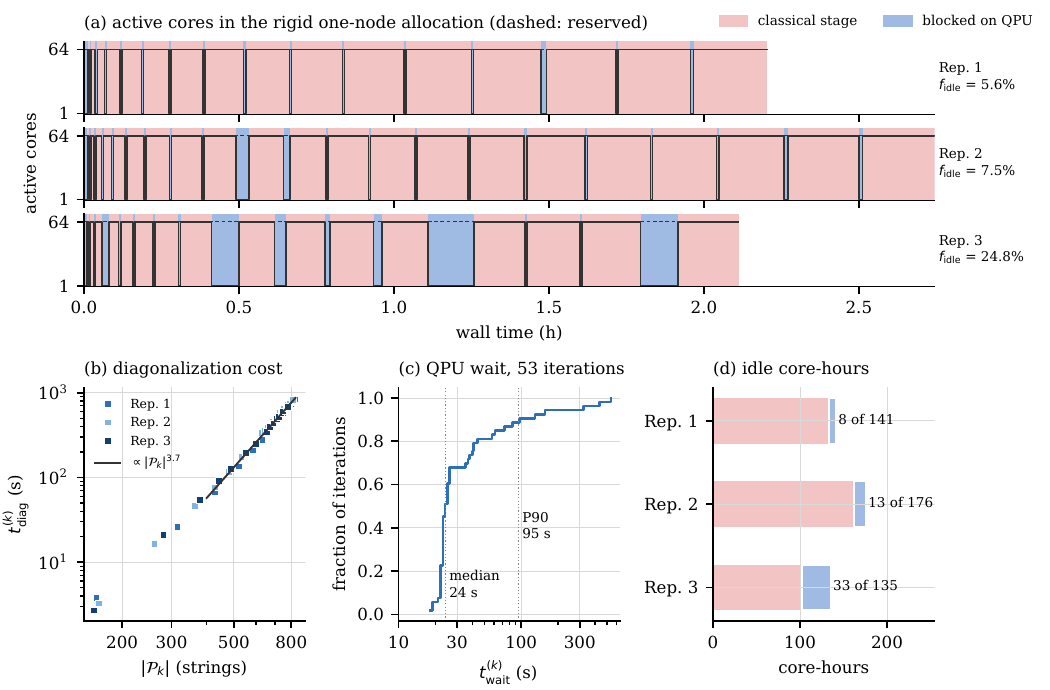}
  \caption{Rigid-allocation baseline of the closed loop (configuration \texttt{s1024\_it15}, one node, 16 MPI ranks $\times$ 4 OpenMP threads). (a) Cores in active use over each repetition against the 64 reserved: within every iteration the allocation first blocks on the QPU call ($t^{(k)}_{\mathrm{wait}}$) and then runs the classical stage. (b) Diagonalization time per iteration against pool size; the line fits $|\mathcal{P}_k|\geq400$. (c) Empirical distribution of $t^{(k)}_{\mathrm{wait}}$ over all 53 iterations (median 24~s, P90 95~s). (d) Reserved core-hours per repetition and the share spent blocked on the QPU: 8, 13, and 33 idle core-hours, the resource a malleable allocation could release.}
  \label{fig:rigid-baseline}
\end{figure*}

%% file: fig_hpc_metrics.tex
\begin{figure*}[t]
  \centering
  \includegraphics[width=\textwidth]{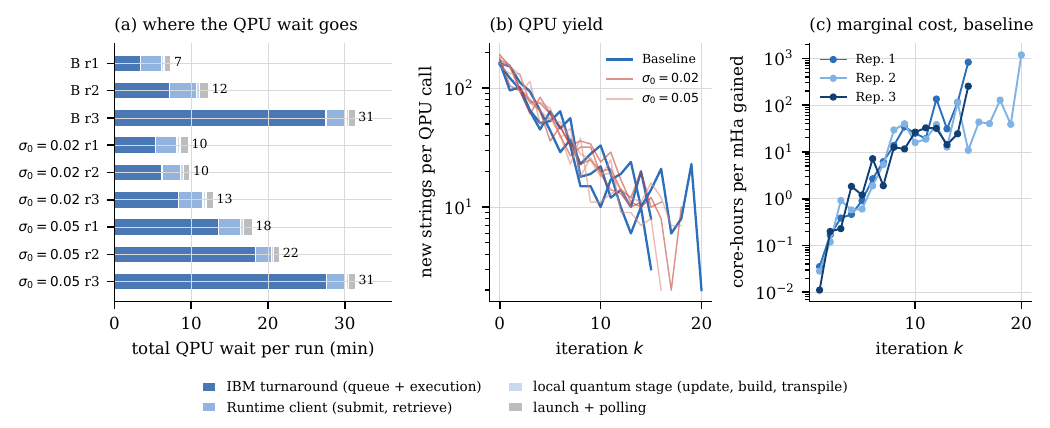}
  \caption{HPC-side metrics of the nine hardware runs. (a) Total time each run blocks on the quantum stage, split into IBM turnaround (queue and execution), Qiskit Runtime client time (submission and result retrieval), local quantum-stage work (amplitude update, circuit construction, transpilation), and subprocess launch plus file polling. (b) New strings added to $\mathcal{P}_k$ by each QPU call (1{,}024 shots, 22--41\% surviving post-selection). (c) Marginal cost of accuracy for the baseline: reserved core-hours of iteration $k$ divided by the reduction in $\delta$ it achieves.}
  \label{fig:hpc-metrics}
\end{figure*}